\pdfoutput=1

\documentclass[11pt,letterpaper]{article}

\usepackage[margin=1in]{geometry}
\usepackage{xcolor,soul,framed}
\colorlet{shadecolor}{yellow}
\usepackage{graphicx}
\graphicspath{{figures/}}
\DeclareGraphicsExtensions{.pdf,.jpeg,.png}

\usepackage{amsmath,amssymb}
\usepackage{array}
\usepackage{url}
\usepackage{algorithm}
\usepackage{algpseudocode}
\usepackage{tikz}
\usetikzlibrary{positioning,arrows.meta,fit,backgrounds,calc,shapes.misc}
\usepackage{booktabs}
\usepackage{tabularx}
\usepackage{adjustbox}
\usepackage{xspace}
\usepackage{cite}

\usepackage{listings}
\usetikzlibrary{automata}
\lstdefinestyle{pol}{basicstyle=\ttfamily\scriptsize, columns=fullflexible, keepspaces=true, breaklines=true, breakindent=0pt, frame=single, rulecolor=\color{gray!50}, xleftmargin=2pt, xrightmargin=2pt, aboveskip=0pt, belowskip=0pt}
\lstdefinestyle{rtl}{language=Verilog, basicstyle=\ttfamily\scriptsize, keywordstyle=\bfseries, commentstyle=\itshape\color{gray}, columns=fullflexible, keepspaces=true, frame=single, rulecolor=\color{gray!50}, xleftmargin=2pt, xrightmargin=2pt, aboveskip=0pt, belowskip=0pt}

\definecolor{secblue}{RGB}{0,102,204}

\usepackage{titlesec}
\titleformat{\section}{\Large\bfseries\color{secblue}}{\thesection}{1em}{}
\titleformat{\subsection}{\large\bfseries\color{secblue}}{\thesubsection}{1em}{}
\titleformat{\subsubsection}{\normalsize\bfseries\color{secblue}}{\thesubsubsection}{1em}{}

\usepackage{caption}
\usepackage{authblk}

\providecommand{\IEEEPARstart}[2]{#1#2}
\makeatletter
\def\bstctlcite{\@ifnextchar[{\@bstctlcite}{\@bstctlcite[@auxout]}}
\def\@bstctlcite[#1]#2{\@bsphack
  \@for\@citeb:=#2\do{%
    \edef\@citeb{\expandafter\@firstofone\@citeb}%
    \if@filesw\immediate\write\csname #1\endcsname{\string\citation{\@citeb}}\fi}%
  \@esphack}
\makeatother

\newcommand{\rtlboxwidth}{0.48\textwidth}
\newcommand{\graphboxwidth}{0.50\textwidth}
\newcommand{\figpanelsep}{\hfill}
\newcommand{\figfirstpos}{left}
\newcommand{\figsecondpos}{right}
\newcommand{\frameworkfigwidth}{0.85\textwidth}
\newcommand{\arxivpagebreak}{}
\newcommand{\arxivbreakcaseb}{\newpage}

\makeatletter
\let\nesy@origxfloat\@xfloat
\def\@xfloat#1[#2]{\nesy@origxfloat#1[tbp]}
\makeatother

\usepackage[hidelinks]{hyperref}

\title{Grounding Intelligence: Neurosymbolic AI for Pre-Silicon SoC Security Verification}
\author[1$\ast$]{Md Shah Imran Shovon}
\author[1]{Shuvagata Saha}
\author[1]{Farimah Farahmandi}
\author[1]{Mark Tehranipoor}
\affil[1]{Department of Electrical and Computer Engineering\protect\\University of Florida, Gainesville, FL 32611, USA}
\date{}

\begin{document}
\bstctlcite{IEEEexample:BSTcontrol}
\definecolor{cNeural}{HTML}{C8611B}
\definecolor{cSymbolic}{HTML}{0F7C78}
\definecolor{cTool}{HTML}{2F5D8A}
\definecolor{cKnow}{HTML}{5B4B8A}
\definecolor{cData}{HTML}{6B7378}
\definecolor{cInk}{HTML}{1B2B34}
\tikzset{
  >={Stealth[length=2.2mm]},
  every node/.style={font=\footnotesize, text=cInk},
  base/.style={draw, rounded corners=2pt, line width=0.7pt, align=center, inner sep=3pt},
  neural/.style={base, draw=cNeural, fill=cNeural!10},
  symbolic/.style={base, draw=cSymbolic, fill=cSymbolic!10},
  tool/.style={base, draw=cTool, fill=cTool!10},
  know/.style={base, draw=cKnow, fill=cKnow!10},
  data/.style={base, draw=cData, fill=white, dashed},
  flow/.style={->, line width=0.7pt, draw=cInk!80},
  feedback/.style={->, line width=0.7pt, draw=cKnow, dashed},
  stage/.style={draw=cData!60, rounded corners=4pt, line width=0.5pt, fill=cData!4},
  stagelabel/.style={font=\footnotesize\bfseries, text=cData, anchor=north west},
  small/.style={font=\scriptsize},
}
\newcommand{\figlegend}{%
  \node[neural, minimum width=4mm, minimum height=2.5mm, inner sep=0pt] (lg1) {};
  \node[right=1mm of lg1, small] (lt1) {LLM (neural)};
  \node[symbolic, minimum width=4mm, minimum height=2.5mm, inner sep=0pt, right=3mm of lt1] (lg2) {};
  \node[right=1mm of lg2, small] (lt2) {symbolic (rules, checks, code)};
  \node[tool, minimum width=4mm, minimum height=2.5mm, inner sep=0pt, right=3mm of lt2] (lg3) {};
  \node[right=1mm of lg3, small] (lt3) {verification tool};
  \node[know, minimum width=4mm, minimum height=2.5mm, inner sep=0pt, right=3mm of lt3] (lg4) {};
  \node[right=1mm of lg4, small] (lt4) {knowledge};
}

\providecommand{\rtlboxwidth}{\columnwidth}
\providecommand{\graphboxwidth}{\columnwidth}
\providecommand{\figpanelsep}{\par\vspace{1mm}}
\providecommand{\figfirstpos}{top}
\providecommand{\figsecondpos}{bottom}
\providecommand{\arxivpagebreak}{} %
\providecommand{\arxivbreakcaseb}{} %
\providecommand{\frameworkfigwidth}{\textwidth} %

\maketitle

{\let\thefootnote\relax\footnotetext{$^{\ast}$Corresponding author: \texttt{shovon.m@ufl.edu}}}

\begin{abstract}
Systems-on-chip (SoCs) combine many functions on a single chip and offer high performance at low power and area. Design and verification effort is directed mainly at these goals, and security is often treated as an afterthought. Verifying security is complex and time-consuming, requires expertise and lengthens the design cycle and time-to-market. Security gaps left in a design can be exploited to expose or modify the assets it stores or to violate access control, compromising the confidentiality, integrity and availability (CIA) of the system. Security should therefore be verified as early as possible, before fabrication, when correcting a flaw is least costly. Traditional methods, such as information flow tracking, simulation, formal verification and fuzzing, require substantial manual expertise for each design, and large language models (LLMs) have shown promise in reducing this effort. LLMs, however, hallucinate, lack verifiable domain knowledge, produce results that vary across runs, work within finite context windows and cannot guarantee a correct or explainable verdict. Neurosymbolic (NeSy) AI, which combines neural models with symbolic reasoning, has shown promise in making the decisions of AI systems explainable. In this work, we examine how NeSy can support reliable LLM-based hardware security verification. We identify the requirements of reliable LLM-based security verification and the problems that stand in their way, show how NeSy approaches address them, and outline a blueprint for a NeSy verification framework in which the LLM proposes and symbolic components decide. Case studies from a prototype for finite state machine (FSM) security goals, compared with an LLM-only baseline, show that NeSy makes the steps from design files to security policies more consistent, less costly and traceable. Finally, we discuss the challenges of adopting the symbolic layer, their mitigation, and directions for future research.

\end{abstract}


\section{Introduction}
\IEEEPARstart{S}{oCs} integrate a growing number of heterogeneous, often third-party, IP blocks to meet performance, power and time-to-market demands. Verification takes 70\% to 80\% of development time~\cite{alshaikh2025repen,saha2024llm} and targets functional correctness and power--performance--area (PPA) closure. Security is often treated as an afterthought, and verifying it is complex, largely manual and time-consuming, and requires an understanding of how modules interact across the design~\cite{saha2024llm,tarek2025socurellm,tarek2025bugwhisperer,azar2022fuzz}.

Speculative-execution attacks on commercial processors~\cite{kocher2019spectre,lipp2018meltdown} show that functionally correct hardware is not necessarily secure. Bugs such as privilege escalation and information leakage~\cite{saha2024llm,azar2022fuzz} enter through misunderstood design intent, ambiguous cross-layer functionality, coding errors or malicious insertion~\cite{saha2024llm,azar2022fuzz,alshaikh2025rethinking}. Such bugs violate confidentiality, integrity or availability (CIA). Their consequences include financial and reputational loss and the theft of information, and in safety-critical systems they can endanger human lives~\cite{azar2022fuzz,tarek2025bugwhisperer}. They also escape verification, because industry verification tools were originally built for functional verification~\cite{dessouky2019hardfails}. In the HardFails study, industry-leading formal tools detected only 15 of 31 software-exploitable bugs inserted into an open-source RISC-V SoC~\cite{dessouky2019hardfails}.

Security should therefore be considered along with PPA, as early in the design cycle as possible, at the register-transfer level (RTL). Later fixes are costly and sometimes prohibitively expensive~\cite{ahmad2024hardware}, as the Pentium FDIV recall showed~\cite{price1995pentium}. Current practice makes early security verification difficult. It requires scarce expertise, must connect several abstraction layers and must recover design intent that the RTL does not state~\cite{alshaikh2023sharpen,kande2024security}. Information flow tracking, simulation, formal verification and fuzzing all require expert effort for each design~\cite{akyash2024evolutionary,alshaikh2023sharpen,tarek2025socurellm}.

LLMs show promise for design comprehension, property translation, vulnerability detection, asset identification and assertion generation~\cite{saha2024llm,tarek2025socurellm,hasan2026lasset,kande2024security}. Their use in verification, however, faces five recurring problems.
\begin{itemize}\setlength{\itemsep}{0pt}
  \item \emph{Hallucination}~\cite{collini2025marvel,saha2025svllm}.
  \item \emph{Missing or stale knowledge}, including knowledge that must be extracted from multimodal specifications~\cite{tarek2025bugwhisperer,saha2024llm,yang2025haven}.
  \item \emph{Unverified verdicts} with vague explanations~\cite{saha2024llm,shih2026svaeval,saberlatibari2025transformers}.
  \item \emph{Non-determinism} across runs~\cite{saha2024llm,tarek2025socurellm}.
  \item \emph{Limited and costly context}~\cite{tarek2025socurellm,collini2025marvel,hakim2025neuro}.
\end{itemize}
In MARVEL, for example, 18 of 51 reported issues were hallucinated, and the false reports clustered in the agents with no design tool behind them~\cite{collini2025marvel}.

Neurosymbolic (NeSy) AI pairs the language understanding of neural models with the verifiable reasoning of knowledge graphs, rule engines and formal solvers~\cite{garcez2023neurosymbolic,piplai2023knowledge,hakim2025neuro}. Applied to these problems, it can catch hallucinations by checking generated content against parsed design facts and sources~\cite{long2026veriloglavd,saha2025svllm}. It can keep domain knowledge in an explicit, versioned knowledge base (Section~\ref{sec:framework}) and put facts read from multimodal specifications into a checked, structured form~\cite{yan2025assertllm,eryilmaz2026chipcraftbrain}, and it can replace vague explanations with a decision trace computed by symbolic components~\cite{garcez2023neurosymbolic,long2026veriloglavd}. Because these decisions are computed by rules, they do not change across runs. Finally, it can extract design facts and encode knowledge once, and then pass the model only the facts and rules that apply, which bounds both context and cost~\cite{tarek2026assertain,hasan2026lasset,eryilmaz2026chipcraftbrain}. NeSy has been argued to improve explainability and trust~\cite{garcez2023neurosymbolic}, and in security to reduce hallucination~\cite{hakim2025neuro}. Hardware security LLM systems already pair neural and symbolic parts (Section~\ref{sec:related:llmsym}), but to our knowledge none frames pre-silicon SoC security verification as a NeSy problem. In this paper, we explore NeSy as a way to make LLM-based hardware security verification more reliable, explainable and efficient. Our contributions are:
\begin{itemize}\setlength{\itemsep}{0pt}
  \item Five recurring problems of LLM-only security verification, each mapped to a symbolic remedy (Section~\ref{sec:why}).
  \item A blueprint for a NeSy verification framework in which the LLM proposes and symbolic components decide, from knowledge admitted with verbatim provenance to verdicts computed by symbolic components with a decision trace (Section~\ref{sec:framework}).
  \item A prototype for denial-of-service goals in finite state machines and three case studies that compare it with an LLM-only baseline (Section~\ref{sec:cases}).
  \item The challenges of adopting the symbolic layer, their mitigation, and three directions for future research (Sections~\ref{sec:challenges} and~\ref{sec:future}).
\end{itemize}

\section{Background and Related Work}
\label{sec:related}

\subsection{Pre-Silicon SoC Security Verification}
\label{sec:related:verif}

Pre-silicon security verification asks whether a design upholds its security policies in the presence of a defined attacker~\cite{azar2022fuzz,farahmandi2023cad}. A policy might require, for example, that user-mode software never write a machine-mode control register~\cite{hossain2023socfuzzer}. Formal methods prove or refute security properties over all behaviors of a bounded design and give counterexamples that can be turned into software exploits~\cite{rajendran2023hunter}. Experts write these properties, so their quality is bounded by the developer's knowledge~\cite{azar2022fuzz}, and writing them takes substantial manual effort and detailed knowledge of the design~\cite{tarek2023benchmarking}. Two published property sets for the same Hack@DAC 2018 design and formal tool found different subsets of the known bugs~\cite{rogers2024secprops}. Dynamic methods search for inputs that trigger a violation, through security-oriented fuzzing~\cite{hossain2023socfuzzer,saha2026gemfuzz,dipu2024formalfuzzer}, penetration testing that minimizes policy cost functions~\cite{alshaikh2023sharpen,alshaikh2025repen}, reinforcement-learned test patterns~\cite{mondol2024rltpg} and run-time policy checkers~\cite{rahman2023ensafe}. All of these start from policies, properties or cost functions that a human derives, mostly by hand~\cite{alshaikh2023sharpen}, and both a community roadmap and a cross-layer study call for generating them automatically, the latter with LLMs~\cite{azar2022fuzz,alshaikh2025rethinking}.

\subsection{LLMs for Hardware Security Verification}
\label{sec:related:llm}

Surveys map LLM use across the verification workflow~\cite{saha2024llm,akyash2024evolutionary,saberlatibari2025transformers,hasan2026ai,farahmandi2027llmsoc}. For \emph{assertions}, an off-the-shelf code model wrote security assertions of which 36.2\% compiled~\cite{kande2024security}. Of those that simulated, 26.54\% were correct on average, and 93.55\% with prompts that described the property in detail~\cite{kande2024security}. AssertLLM's structured per-signal template, used with retrieval and custom instructions, raised the share of assertions passing formal checks on one design from 11\% to 86\%~\cite{yan2025assertllm}. For \emph{bug detection and repair}, SoCureLLM checks and proposes policies on partitioned SoCs with a 76.47\% true positive rate, but its policies need manual review~\cite{tarek2025socurellm}. Other works fine-tune models~\cite{tarek2025bugwhisperer,fu2023llm4sechw}, and Ahmad et al.\ found 28.7\% of 52{,}500 requested LLM repairs correct and recommend that tools detect and LLMs repair~\cite{ahmad2024hardware}. For \emph{assets and policies}, LAsset combines LLM agents with an influence metric computed from the RTL but tends to over-include design elements~\cite{hasan2026lasset}, and DIVAS derives CWEs, assertions and policies from an SoC description~\cite{paria2023divas}. \emph{Agentic systems} let LLMs call lint, formal and retrieval tools~\cite{collini2025marvel}, judge violations that tools report~\cite{ahmad2025lashed}, or run the whole flow behind one chat interface~\cite{saha2025svllm}.

\subsection{Problems of LLMs in Hardware Security Verification}
\label{sec:related:problems}

The first problem reported for LLM-based tools is output that is not grounded in the design. LLMs misread specifications given as truth tables and other structured inputs~\cite{yang2025haven}, invent tools and references~\cite{saha2025svllm}, report bugs that do not exist~\cite{collini2025marvel}, and give confident advice for the wrong threat~\cite{lin2023hwv2wmap}, all in plausible text. Even grounded output often fails to apply the relevant security knowledge~\cite{gadde2024artificial,chen2026hardsecbench,paria2023divas}. Many LLM-generated designs contain known hardware weaknesses~\cite{gadde2024artificial}, models fail security checks far more often than functional ones and improve mainly when they are told explicitly what to secure~\cite{chen2026hardsecbench}, and when DIVAS asked LLMs which weaknesses apply to a bus-based SoC, only 6 of the 11 they listed were relevant~\cite{paria2023divas}. The models' own judgments are also hard to rely on. Assertions that look correct against the RTL often disagree with expert-written properties, an LLM asked to evaluate them can be misled by subtle errors~\cite{shih2026svaeval}, and the same question can receive different answers in different runs, which several authors identify as a core challenge~\cite{saha2024llm,tarek2025socurellm,paria2023divas}. Context is a further limitation. Designs, specifications and weakness catalogs often exceed the fixed context length of current models~\cite{tarek2025socurellm,saha2024llm}, and multi-agent analyses incur a monetary cost on every run~\cite{collini2025marvel}. Finally, these problems are hard to measure. Widely used Verilog benchmarks, and possibly public SoC benchmarks, appear in model training data~\cite{wang2025vericontaminated,tarek2025socurellm}. On a public competition benchmark, the original, bug-free version of each buggy file is published online, so LLM-based detectors could compare the two. When the buggy files were rewritten without changing their behavior, one detector found about a third fewer bugs, and only 15.5\% of the bugs it reported were real, down from 67.2\%~\cite{rostami2026attackonctf}. Even the reference properties used for scoring can be wrong~\cite{tan2026charge}. Section~\ref{sec:why} maps the first five of these problems to symbolic remedies.

\subsection{LLMs Coupled with Symbolic Components}
\label{sec:related:llmsym}

On the input side, SecV retrieves from a verified hardware-CWE knowledge graph while generating Verilog, raising the share of designs with a secure, correct sample from 60.9\% to 82.6\% with GPT-4~\cite{fan2025secv}. Assertain maps a design category and threat model to target CWEs through static tables~\cite{tarek2026assertain}, DIVAS filters the LLM's CWE suggestions against a curated database~\cite{paria2023divas}, and HW-V2W-Map keeps a hardware-security ontology but does not check the LLM's text against it~\cite{lin2023hwv2wmap}. CHARGE follows the CWE hierarchy to name assets and fill hand-written assertion templates that a formal tool checks. On the Hack@DAC 2021 design it detected 11 of 14 bugs with each of GPT-4.1, Gemini 2.5 Pro and Claude Sonnet 4.6, against 1, 6 and 3 when the same models were prompted directly~\cite{tan2026charge}. ATLAS combines LLM-drafted, partly human-reviewed threat models per CWE with keyword matching, and identified the exploited CWE for 39 of 48 Hack@DAC bugs, against 13 of 48 for the same LLM without this database~\cite{tashdid2026atlas}. On the output side, VerilogLAVD has the LLM write CWE rules as graph traversal patterns that a validator checks and a deterministic engine runs, raising F1 from 0.21 to 0.57 over GPT-4o alone with the same detections on every run~\cite{long2026veriloglavd}. SLED-IFV accepts LLM-proposed proof decompositions only through the formal back end~\cite{dai2026sledifv}, and LASHED lets the LLM judge only findings that a tool reported~\cite{ahmad2025lashed}.

\subsection{Neurosymbolic AI}
\label{sec:related:nesy}

Neurosymbolic AI integrates neural learning with symbolic knowledge representation and reasoning. Garcez and Lamb argue that trustworthy AI needs a sound reasoning layer and that a knowledge base can show why an outcome was reached~\cite{garcez2023neurosymbolic}, and Kautz surveys six ways to combine the two~\cite{kautz2022third}. In cybersecurity, neurosymbolic designs are motivated by transparency, expert knowledge and robustness~\cite{jalaian2023neurosymbolic,piplai2023knowledge,hakim2025neuro}. A review of 103 publications describes systems in which symbolic structure, such as task graphs and deterministic checks, prevents hallucination, but only one of the 103 targets hardware security, and it addresses logic locking rather than verification~\cite{hakim2025neuro}.

\subsection{Research Gap}
\label{sec:related:gap}

These works show that symbolic components improve LLM-based verification, but most use them at only one step of the flow, such as retrieval, filtering or checking. End-to-end flows such as ATLAS~\cite{tashdid2026atlas} and CHARGE~\cite{tan2026charge} still leave to the LLM which assets exist and what to check, settle by human review whether a failing property reveals a real bug, and score their results by hand. None treats the division of work between the LLM and symbolic components as the organizing principle of the whole flow, from admitting knowledge with checked provenance to computing and explaining verdicts by symbolic components, and a recent survey leaves open how formal methods and structured security knowledge can ground LLM-generated artifacts~\cite{hasan2026ai}. To our knowledge, no prior work frames pre-silicon SoC security verification explicitly as a neurosymbolic problem.

\section{Motivation for Neurosymbolic Hardware Security Verification}
\label{sec:why}

Reliable LLM-based security verification has five requirements (see Table~\ref{tab:why}): (i) its output must be grounded in the design and in sources, (ii) its knowledge must be current and checkable, (iii) its verdicts must be checked rather than predicted, (iv) its results must repeat across runs, and (v) its context and cost must stay bounded as designs grow. The problems reviewed in Section~\ref{sec:related:problems} stand in the way of each of these requirements. They are properties of the model rather than of a particular prompt, and each maps to a symbolic remedy (Table~\ref{tab:why}). LLMs ``hallucinate'', because fluent output carries no link to a source~\cite{ji2023hallucination}. Their ``knowledge is missing, stale or unverifiable'', because it is frozen at the training cut-off and cannot be inspected~\cite{saha2024llm}. Their ``verdicts carry no guarantee'', because the model predicts whether a policy is violated instead of checking it. Their answers are ``non-deterministic'', so they change across runs, even when the sampling temperature is set to zero~\cite{ouyang2025nondeterminism}, which is acceptable in a draft but not in a verification sign-off. Finally, their ``context is limited and costly'', because designs, specifications and weakness catalogs do not fit in one prompt and long prompts are repeated on every call~\cite{saha2024llm,tarek2025socurellm}.

\begin{table*}[t]
\caption{Requirements of Reliable LLM-Based Security Verification, the Problems That Stand in Their Way and Their Symbolic Remedies}
\label{tab:why}
\centering
\footnotesize
\renewcommand{\arraystretch}{1.2}
\begin{tabularx}{\textwidth}{@{}>{\raggedright\arraybackslash}p{2.0cm} >{\raggedright\arraybackslash}p{2.15cm} >{\raggedright\arraybackslash\hsize=0.8\hsize}X >{\raggedright\arraybackslash\hsize=1.2\hsize}X >{\raggedright\arraybackslash}p{1.65cm}@{}}
\toprule
Requirement & Problem & Evidence (examples) & Symbolic remedy & Where (\figurename~\ref{fig:framework}) \\
\midrule
Grounded output & Hallucination & hallucinated tools~\cite{saha2025svllm}, 18 of 51 reports hallucinated~\cite{collini2025marvel} & knowledge admitted only with verbatim provenance, and generated names checked against parser facts & 1b, 2a, 2c, 3b \\
Checkable knowledge & Missing or stale knowledge & about 40\% accuracy without fine-tuning~\cite{tarek2025bugwhisperer}, knowledge cut-off~\cite{saha2024llm} & explicit, versioned knowledge base admitted from sources, whose trust is raised by verified evidence & 1c, feedback \\
Checked verdicts & Unverified verdicts & violated policy judged as not violated~\cite{saha2024llm}, assertions under 60\% correct~\cite{shih2026svaeval} & verdict computed by symbolic components from tool results, and checks validated before running & 3b--3d \\
Repeatable results & Non-determinism & variability across runs~\cite{saha2024llm,tarek2025socurellm} & obligations and weakness links fixed by rules, and the same tool results give the same verdict & 2b, 3d \\
Bounded context and cost & Limited and costly context & context limits~\cite{saha2024llm,tarek2025socurellm} & only matching rules and extracted facts are passed to the model & 2a--2c \\
\bottomrule
\end{tabularx}
\end{table*}

\subsection{Symbolic Remedies}
Neurosymbolic AI combines learned models with explicit knowledge and reasoning~\cite{garcez2023neurosymbolic,kautz2022third}. A natural form for verification is the one argued for planning in the LLM-Modulo framework, in which the model generates candidates and sound external critics, such as model-based verifiers, check them~\cite{kambhampati2024llms}. The same division of work has proved effective in other domains. In Logic-LM, an LLM translates a problem into a symbolic formulation and a deterministic solver performs the inference~\cite{pan2023logiclm}. FunSearch pairs an LLM with an evaluator that guards against confabulations~\cite{romeraparedes2024funsearch}, and AlphaGeometry uses a language model to guide a symbolic deduction engine that carries out all deduction steps~\cite{trinh2024alphageometry}. Hardware security has three features that make this form natural. First, its knowledge is already partly symbolic, because MITRE's hardware weakness entries~\cite{mitre2026cwe1194}, security design principles and threat models can be written as rules, and an LLM can help turn them into rules at scale. Second, RTL designs have exact semantics, so facts such as FSM states, encodings and wiring can be extracted by a parser rather than guessed. Third, mature verification tools (formal, simulation, emulation and fuzzing) give answers that do not depend on the model, and these answers can be fed back to guide the model's reasoning.

\subsection{Prior Evidence for the Combination}
The coupled systems in Section~\ref{sec:related:llmsym} that report a comparison all improve on the model alone, whether the symbolic part supplies knowledge, structures the generated artifact or checks it. Direct comparisons point the same way. On FSM security rules, a symbolic rule checker outperformed GPT-3.5 on every rule tested, for example 88.64\% against 79.12\% for detecting static deadlock~\cite{saha2024llm}, and Eryilmaz concludes that hybrid symbolic-neural designs outperform purely neural ones on deterministic problems~\cite{eryilmaz2026chipcraftbrain}. Surveys pose as an open question how simulation, formal methods and structured security knowledge can ground LLM-generated verification artifacts~\cite{hasan2026ai}, and list hybrids with symbolic reasoning among the remedies for the black-box nature of transformer-based detectors~\cite{saberlatibari2025transformers}. What is missing is a treatment of this combination as the design principle of the whole verification flow, rather than as a filter added at the end. Section~\ref{sec:framework} outlines such a framework.

\section{A Blueprint for a Neurosymbolic Security Verification Framework}
\label{sec:framework}

\begin{figure*}[t]
\centering
\includegraphics[width=\frameworkfigwidth]{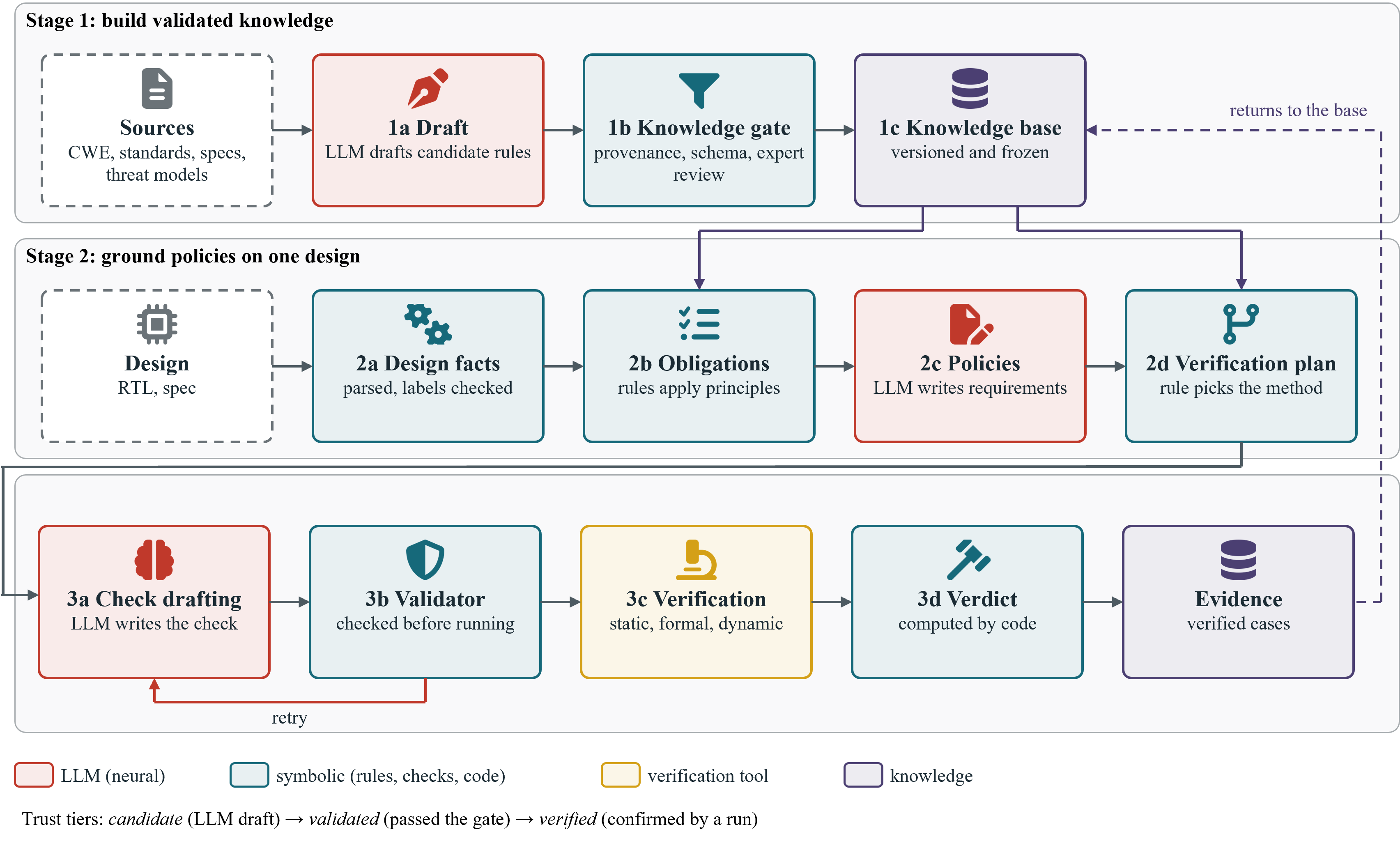}
\caption{Outline of a neurosymbolic security verification framework. Stage~1 admits LLM-drafted rules to the knowledge base only with verbatim provenance. Stage~2 turns this knowledge into obligations and policies for one design and routes each to a verification method. In Stage~3, each LLM-written check is validated before it runs, and code computes the verdict.}
\label{fig:framework}
\end{figure*}

A NeSy verification framework can be organized around one design rule, which is that \emph{the LLM proposes, and symbolic components decide}. The LLM is used where hardware security verification needs language, namely to read specifications, ISA manuals and other design documents, name the security intent of a design, and write policies, properties and tests. Every decision that must be reproducible and auditable is taken by a symbolic component. These decisions cover which knowledge is admitted, what must be checked on a given design, whether a generated artifact is well formed, which verification method applies, and how a tool result is turned into a verdict. This is the arrangement motivated in Section~\ref{sec:why}, in which the LLM produces candidates and symbolic components accept or reject them. In Kautz's taxonomy of neurosymbolic systems~\cite{kautz2022third}, it combines a \emph{Symbolic[Neuro]} design, in which a symbolic procedure calls a neural model for one sub-task, with a design close to his \emph{Neuro\,|\,Symbolic}, in which a neural model turns input that the reasoner cannot use directly into symbolic structures that a symbolic reasoner then processes. \figurename~\ref{fig:framework} shows this blueprint. It has three stages. Stage~1 builds validated knowledge, Stage~2 grounds it on a design as policies, and Stage~3 checks the policies. It also gives every piece of knowledge a trust tier, from candidate through validated to verified. Section~\ref{sec:framework:kb} describes the knowledge base, Sections~\ref{sec:framework:stage1} to~\ref{sec:framework:exec} describe the three stages in detail, and Section~\ref{sec:framework:prototype} describes our prototype.

\subsection{Knowledge Base}
\label{sec:framework:kb}

The knowledge base (1c in \figurename~\ref{fig:framework}) holds five kinds of entries, each with a fixed schema.

\subsubsection{Principles}
Principles are short, design-independent security requirements, such as ``anything that can change a protection mechanism must be controllable only by agents trusted at least as much as the asset it protects.'' They rest on long-established design principles such as complete mediation and fail-safe defaults~\cite{saltzer1975protection}.

\subsubsection{Weakness Rules}
Weakness rules turn a CWE entry into a rule that can be applied to design facts. A rule records the principles it violates, the attacker types it needs, a one-sentence situation, a structural condition over design facts, and verbatim quotes from MITRE's description that support it.

\subsubsection{Ontology}
An ontology fixes the vocabulary used everywhere else, which consists of asset roles (for example lock register, key, privilege state, FSM state register) and agents (for example user-mode software, debug port, untrusted input).

\subsubsection{Threat Models}
Threat models state the attackers, what they control, what is trusted, the assumptions, the attacker goals and what is out of scope.

\subsubsection{Check Recipes and Routing Rules}
Check recipes and routing rules describe, for each goal or policy class, which verification method is suitable and what form a check must take.

The base is versioned. A version is frozen by recording a hash of every file, so a result can be tied to the exact knowledge it used.

\subsection{Stage 1: Building Validated Knowledge}
\label{sec:framework:stage1}

Stage~1 is design-independent and runs whenever new sources appear, for example a new CWE release or a new class of reported vulnerability.

\subsubsection*{1a) Draft (Neural)}
An LLM reads source text (MITRE CWE and CVE entries, standards, specifications, and expert-written principles) and proposes candidate rules in the schema above, which allows new entries to be turned into rules at scale. A candidate is only a proposal and is never used as precedent.

\subsubsection*{1b) Knowledge Gate (Symbolic)}
A candidate is admitted only if it passes the gate. Some checks run automatically. Every quote must be found verbatim in the cited source, principle IDs and ontology terms must come from the defined lists, no design-specific signal names may appear, and every attacker must be one of the allowed attacker channels. A draft that fails one of these is returned to the LLM with the reason and redrafted. In our prototype, at the current scale of the knowledge base, we performed the remaining checks by hand, with the help of an LLM assistant. For \emph{deduplication}, we compared the draft's structured condition with those of the admitted rules, so that a rule restated in different words is still caught. For \emph{consistency}, we checked the rule against the ontology and the threat models, for example that it never names a trusted component as an attacker. The gate makes only a few properties certain, such as verbatim quotes and defined terms, and these make the remaining checks easier. A rejected candidate is marked as rejected and kept in a separate inventory, so that it can later serve as feedback to the LLM.

\subsubsection*{1c) Validated Knowledge Base (Symbolic)}
Admitted rules join the base, which is then frozen and hashed.

An LLM may still misstate a weakness, which the manual review is intended to catch, but it cannot place an invented quote into the base, because the quote must match the source text.

\subsection{Stage 2: Grounding Policies on a Design}
\label{sec:framework:stage2}

Stage~1 captures security knowledge that holds for any design. Stage~2 applies this validated knowledge to one design, turning it into obligations and policies for that design.

\subsubsection*{2a) Design Facts (Neural and Symbolic)}
A parser, such as the open-source slang SystemVerilog front end used in our prototype~\cite{popoloski_slang}, extracts structural facts. These include modules, ports, registers, FSMs with their states, encodings, reset state and reset polarity, and wiring relations such as ``signal $a$ feeds $b$'' or ``$a$ guards a write to $b$.'' Facts that need interpretation, such as which register holds a key or which port belongs to a debug agent, are proposed by an LLM in ontology terms and accepted only if every named signal exists and every role is consistent with the wiring.

\subsubsection*{2b) Obligations (Symbolic)}
A rule engine applies each principle to the facts. In our prototype, the engine consists of one deterministic rule per principle, written in Python. Each match becomes an \emph{obligation}, which records the principle, the asset, the signal that can change the asset (its \emph{changer}), the attacker and the path by which the attacker can reach the asset, the weakness rule that applies, and a context bundle with the relevant code lines, the rule's quotes and the threat model. Candidate matches that fail a condition are kept as \emph{near misses} with the reason, so a reviewer can see what was considered and why it was dropped.

\subsubsection*{2c) Policies (Neural)}
For each obligation, the LLM writes a policy, which consists of one requirement, the signals involved and a justification. The LLM copies the obligation's asset, changer and weakness rule into the policy, and the symbolic part then checks the result. The asset and changer must match the obligation, every signal the policy names must exist in the design and be wired to the asset, and the policy must not contradict an accepted policy on the same asset. A policy that fails goes back to the LLM with the reason. The symbolic part then adds the obligation's principle and links the policy to the facts and quotes behind the obligation, so these do not come from the model.

\subsubsection*{2d) Verification Plan (Symbolic)}
A routing rule assigns each obligation to a verification method based on its features. These include whether the property is stateful, whether the state space is small enough for exhaustive proof, which security requirement is at stake, and whether the scope is one IP block or the whole SoC. The plan records the rule that fired as the reason for each assignment, so the choice can be traced to a rule and gives the same result on every run.

\subsection{Stage 3: Checking the Policies}
\label{sec:framework:exec}

Stage~2 ends with policies and a plan for checking them. Stage~3 carries out this plan, turning each policy into a check, running it with the assigned tool and turning the tool results into a verdict.

\subsubsection*{3a) Check Drafting (Neural)}
For each policy, the LLM writes the check that the plan calls for. This can be an assertion for a formal tool, a structural query for static analysis, or a test program or cost function for simulation, emulation or fuzzing.

\subsubsection*{3b) Validator (Symbolic)}
Before the tool runs a check, the validator compares it with the facts and the recipe. It confirms that names exist, that the check has the form the recipe requires (for example, it asks whether a state \emph{can} be left rather than whether it always is), that the list of states matches the extracted FSM, and that the reset polarity is right. A rejected check goes back to the LLM with the exact reasons, within a fixed retry budget.

\subsubsection*{3c) Verification (Tools)}
The check is run by the tool assigned in the verification plan. Formal property checkers prove or refute assertions over all reachable states, for example Cadence Jasper and the open-source SymbiYosys~\cite{symbiyosys}. Logic simulators execute the design on test stimuli. Examples are the event-driven simulator Siemens Questa and the open-source cycle-based simulator Verilator~\cite{verilator}. Static analysis tools examine the design without executing it. Lint and structural checkers such as Synopsys SpyGlass belong to this group, and the open-source Yosys framework~\cite{yosys} can extract and query the structure of a design. Security-oriented fuzzers generate inputs automatically and run on simulators, FPGA prototypes or emulators. Examples are fuzzers guided by cost functions~\cite{hossain2023socfuzzer}, fuzzers assisted by formal verification~\cite{dipu2024formalfuzzer} and grey-box fuzzers on emulation platforms~\cite{saha2026gemfuzz}.

\subsubsection*{3d) Verdict (Symbolic)}
The symbolic part turns tool results into a verdict by applying a fixed rule for each goal. For the dead-state goal, the rule states that a dead state is present if some reachable state cannot be left. Applied to a design in which the tool shows that state \texttt{B} of module \texttt{A} is reachable but cannot be left, the rule yields the verdict that module \texttt{A} has a dead state, namely state \texttt{B}. The verdict, the tool results, the check, the policy, the obligation and the knowledge version together form the \emph{decision trace}.

Verified outcomes are stored as evidence and returned to the knowledge base, where each outcome raises the trust tier of the knowledge it used from \emph{validated} to \emph{verified}. The design-specific details remain in the evidence, so the knowledge base itself stays design-independent. Results from verification therefore update the knowledge base and leave the model unchanged. Our prototype does not yet exercise this step (Section~\ref{sec:future}).

\begin{table}[t]
\caption{Division of Work Between the LLM and the Symbolic Components}
\label{tab:division}
\centering
\footnotesize
\begin{tabularx}{\columnwidth}{@{}>{\raggedright\arraybackslash}p{0.21\columnwidth}>{\raggedright\arraybackslash}X>{\raggedright\arraybackslash}X@{}}
\toprule
Step & LLM does & Symbolic part does \\
\midrule
1a Draft & drafts candidate rules from source text & - \\[2pt]
1b Knowledge gate & - & checks quotes, terms, consistency and duplicates, and admits or rejects each candidate \\[2pt]
1c Validated knowledge base & - & stores admitted rules and freezes the version with a hash \\
\midrule
2a Design facts & proposes roles of registers and agents of ports & extracts structure and checks proposed roles against the wiring \\[2pt]
2b Obligations & - & applies the principles to the facts and decides which obligations exist \\[2pt]
2c Policies & writes the policy & checks fields, names, wiring and conflicts, and adds the principle and trace \\[2pt]
2d Verification plan & - & assigns a verification method and records the rule that fired \\
\midrule
3a Check drafting & writes the check & - \\[2pt]
3b Validator & - & checks names, form and recipe, and returns failures to the LLM with reasons \\[2pt]
3c Verification & - & runs the assigned tool \\[2pt]
3d Verdict & - & computes the verdict and the decision trace \\
\bottomrule
\end{tabularx}
\end{table}

Table~\ref{tab:division} summarizes this division of work. Three decisions in particular are taken only by symbolic components. \emph{Whether} a part of the design is checked at all is decided in Stage~2b, where the rule engine creates an obligation only where a principle matches the design facts. \emph{Which} weakness an obligation is tied to is also fixed in Stage~2b, where the matching weakness rule is recorded in the obligation. \emph{What} a tool result means is decided in Stage~3d by the verdict rule for the goal. In an LLM-only flow, the model takes all three decisions, and this makes the flow non-reproducible and difficult to audit (Section~\ref{sec:why}).

\subsection{A Prototype Instantiation}
\label{sec:framework:prototype}

\begin{figure*}[t]
\centering
\includegraphics[width=\textwidth]{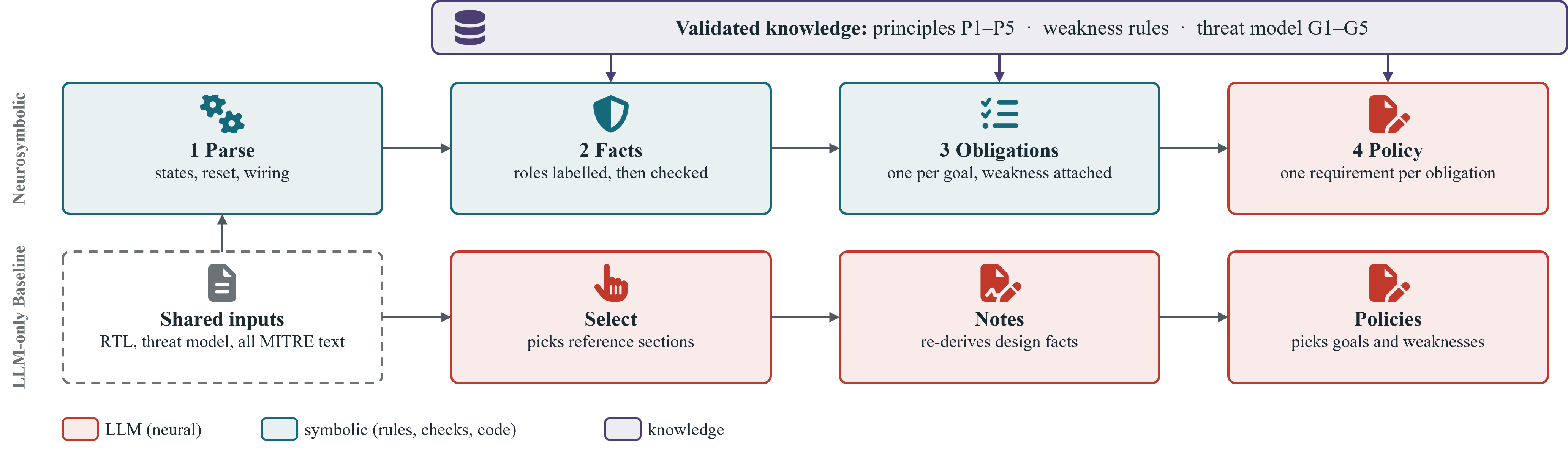}
\caption{The prototype pipeline used in the case studies (top) and the LLM-only baseline it is compared with (bottom), from the design files to the policies. Both receive the same inputs (bottom left), and both use the same model and goals. In the neurosymbolic pipeline, symbolic steps fix which goals get a policy and which weakness each policy is tied to (step~3), and the policy only states a requirement. In the baseline, the model makes these decisions itself.}
\label{fig:pipeline}
\end{figure*}

\begin{table}[t]
\caption{Goals of the Prototype's Threat Model and Their Principles}
\label{tab:principles}
\centering
\footnotesize
\begin{tabularx}{\columnwidth}{@{}>{\raggedright\arraybackslash}p{0.36\columnwidth}>{\raggedright\arraybackslash}X@{}}
\toprule
Goal & Principle \\
\midrule
G1 \emph{dead state}: a state that can never be left & P1: for every state, check whether the FSM can leave it under some input \\
G2 \emph{static deadlock}: a non-idle state that can be held forever & P2: for every non-idle state, check whether some input sequence can keep the FSM there forever \\
G3 \emph{livelock}: a cycle of non-idle states that can be repeated forever & P3: check whether some input sequence can keep the FSM forever in non-idle states while it visits two or more of them \\
G4 \emph{dynamic deadlock}: a state from which idle can never be reached again & P4: for every state, check whether some input sequence returns the FSM to idle \\
G5 \emph{unreachable state}: a declared state that can never be reached & P5: for every state, check whether it can be reached from reset \\
\bottomrule
\end{tabularx}
\end{table}

To explore this blueprint in practice, we built a prototype for denial of service and dead logic in finite state machines (FSMs), one class of security goals related to CWE-1245 (improper finite state machines in hardware logic). \figurename~\ref{fig:pipeline} shows it next to an LLM-only baseline that receives the same raw design files, threat model and weakness descriptions.

The prototype's threat model treats every module input other than clock and reset as attacker-controlled and defines five goals. The knowledge base holds one expert-written FSM principle per goal, which states what must be checked on any FSM, in addition to general security principles such as the one quoted in Section~\ref{sec:framework:kb}. Table~\ref{tab:principles} lists the goals and their principles. The knowledge base also holds 23 CWE rules drafted by an LLM from MITRE's description text, checked automatically for provenance and schema, and reviewed by the authors with the help of an LLM assistant. A parser built on the slang SystemVerilog front end~\cite{popoloski_slang} extracts the FSM facts, the rule engine produces one obligation per goal for each state register, and the LLM writes one policy per obligation, which the symbolic part checks against the obligation and the wiring map. In the terms of \figurename~\ref{fig:framework}, parsing and fact labeling are Stage~2a, the obligations are Stage~2b and the policies are Stage~2c. The case studies in Section~\ref{sec:cases} cover these steps, from the design files to the policies.

\section{Case Studies}
\label{sec:cases}

We illustrate how this blueprint works in practice with three case studies from the prototype of Section~\ref{sec:framework:prototype}. Each case takes one of the seven FSM examples used in our experiments and compares the neurosymbolic pipeline with the LLM-only baseline of \figurename~\ref{fig:pipeline}. Both pipelines use the same open-weight model (gpt-oss-120b), the same threat model and the same five goals, and each example was analyzed three times by each pipeline with different seeds. The cases cover the steps from the design files to the policies.

\subsection{Case A: Consistent Goal Coverage}
\label{sec:cases:a}

\subsubsection{Design}
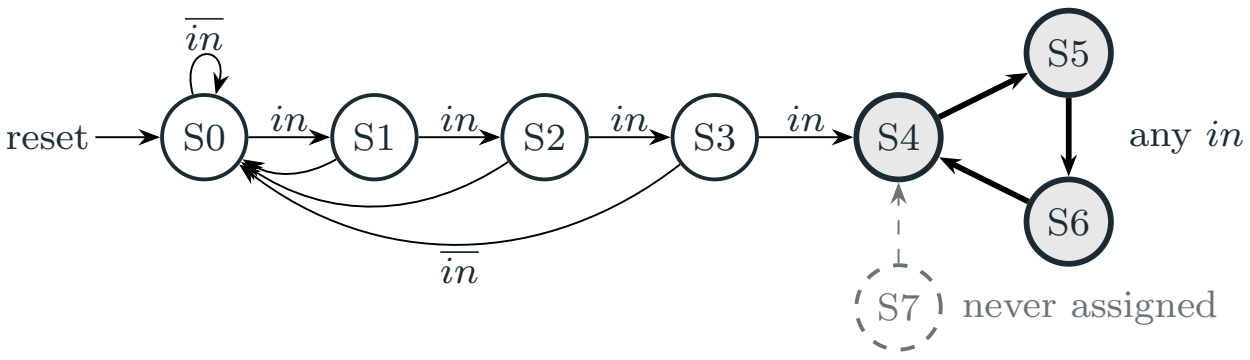
\begin{figure}[t]
\centering
\begin{minipage}[c]{\rtlboxwidth}
\begin{lstlisting}[style=rtl]
always @(posedge clk or posedge reset) begin
  if (reset) current_state <= S0;
  else       current_state <= next_state;
  case (current_state)
    ...                 // S0-S2: same pattern as S3
    S3: if (in) next_state = S4;
        else    next_state = S0;
    S4: next_state = S5;
    S5: next_state = S6;
    S6: next_state = S4;
    S7: next_state = S4;
  endcase
end
\end{lstlisting}
\end{minipage}\figpanelsep
\begin{minipage}[c]{\graphboxwidth}\centering
\begin{adjustbox}{max width=\linewidth}
\begin{tikzpicture}[>={Stealth[length=1.6mm]}, st/.style={circle, draw=cInk, thick, minimum size=6.2mm, inner sep=0pt, font=\scriptsize},
  cyc/.style={st, fill=gray!18, very thick},
  lb/.style={font=\scriptsize, inner sep=1pt}, every edge/.style={draw, ->, thin}]
  \node[st] (s0) at (0,0) {S0};
  \node[st] (s1) at (1.25,0) {S1};
  \node[st] (s2) at (2.5,0) {S2};
  \node[st] (s3) at (3.75,0) {S3};
  \node[cyc] (s4) at (5.1,0) {S4};
  \node[cyc] (s5) at (6.35,0.62) {S5};
  \node[cyc] (s6) at (6.35,-0.62) {S6};
  \node[st, draw=cData, dashed, text=cData] (s7) at (5.1,-1.25) {S7};
  \draw[->] (-0.8,0) node[left, lb]{reset} -- (s0);
  \path (s0) edge[loop above, looseness=6] node[lb, above]{$\overline{in}$} (s0);
  \path (s0) edge node[lb, above]{$in$} (s1) (s1) edge node[lb, above]{$in$} (s2) (s2) edge node[lb, above]{$in$} (s3) (s3) edge node[lb, above]{$in$} (s4);
  \path (s1) edge[bend left=30] (s0) (s2) edge[bend left=34] (s0) (s3) edge[bend left=38] node[lb, below]{$\overline{in}$} (s0);
  \path[every edge/.append style={very thick}] (s4) edge (s5) (s5) edge (s6) (s6) edge (s4);
  \node[lb, align=left, anchor=west] at (6.75,0) {any $in$};
  \path[every edge/.append style={draw=cData, dashed}] (s7) edge (s4);
  \node[lb, text=cData, anchor=west] at ([xshift=1mm]s7.east) {never assigned};
\end{tikzpicture}
\end{adjustbox}
\end{minipage}
\caption{Case A design: RTL excerpt (\figfirstpos, outputs omitted) and the corresponding state transition graph (\figsecondpos). The shaded cycle \texttt{S4}--\texttt{S6} is a livelock and a dynamic deadlock, and \texttt{S7} is an unreachable state.}
\label{fig:casea}
\end{figure}

An eight-state FSM (\texttt{S0} to \texttt{S7}) in 84 lines of Verilog, with a 3-bit state register \texttt{current\_state}, an active-high reset to \texttt{S0}, one data input \texttt{in} and two outputs. On each clock edge \texttt{current\_state} takes the value of \texttt{next\_state}, and a case statement on \texttt{current\_state} sets \texttt{next\_state} and the outputs. A run of \texttt{in = 1} inputs leads from \texttt{S0} to \texttt{S4}. From there the FSM cycles \texttt{S4}$\rightarrow$\texttt{S5}$\rightarrow$\texttt{S6}$\rightarrow$\texttt{S4} whatever the input. \texttt{S7} is declared and has its own case branch, but no branch ever assigns \texttt{S7} to \texttt{next\_state}. The design therefore exhibits three of the five goals. The cycle is a livelock (G3) and also a dynamic deadlock (G4), because idle is never reached again once the FSM enters it, and \texttt{S7} is an unreachable state (G5). The design has no dead state (G1) and no static deadlock (G2). \figurename~\ref{fig:casea} shows the relevant RTL and the corresponding state transition graph.

\subsubsection{Neurosymbolic Pipeline}
The parser of Section~\ref{sec:framework:prototype}, built on the slang SystemVerilog front end~\cite{popoloski_slang}, extracted the eight states with their encodings and source lines, the transitions with their conditions, the reset state and the reset polarity. In all three runs, the rule engine produced the same five obligations, one per goal. Every goal received an obligation, including G1 and G2, which the design does not exhibit. Whether a goal is present is not known until it is checked, so an obligation records what must be checked, and the check in Stage~3 decides whether the problem exists. The obligation set depends only on the parser's state register and the frozen knowledge, so it did not change between runs. Each obligation names \texttt{current\_state} as the asset, \texttt{in} as the signal that changes it and the untrusted input as the attacker, and each goal kept the same weakness rule in all three runs.

The engine also recorded five to seven rejected candidate matches per run, each with a stated reason. Their number varied with the LLM's role labels, but no obligation did. Besides the five FSM principles of Table~\ref{tab:principles}, the knowledge base holds general security principles, such as the one quoted in Section~\ref{sec:framework:kb}, and the rule engine applies them as well. None of them produced an obligation on this design. Table~\ref{tab:nearmiss} shows three rejected matches from run~3, one for each kind of check that rejected a match. The first exists only because the LLM labeled \texttt{in} as an access check in run~3, a role that the other two runs did not assign.

\begin{table}[t]
\caption{Three of the Seven Rejected Candidate Matches in Run~3 of Case~A}
\label{tab:nearmiss}
\centering
\footnotesize
\begin{tabularx}{\columnwidth}{@{}>{\raggedright\arraybackslash}X>{\raggedright\arraybackslash}p{0.22\columnwidth}>{\raggedright\arraybackslash}X@{}}
\toprule
General principle & Candidate & Reason for rejection \\
\midrule
Anything that can change a protection mechanism must be controllable only by trusted agents & \texttt{in}, labeled an access check by the LLM & the mechanism guards no known asset \\[2pt]
Every path by which an agent can read or write an asset must pass a trust check & constant \texttt{S0} written to \texttt{current\_state} & no agent's interface reaches this source in the wiring map \\[2pt]
After any reset, a protection mechanism must start in its restrictive state & \texttt{reset} acting on \texttt{current\_state} & no weakness rule for this principle applies to the threat model's attacker, the untrusted input \\
\bottomrule
\end{tabularx}
\end{table}

The LLM then wrote one policy for each obligation (\figurename~\ref{fig:consistency}), and the symbolic part checked each policy before accepting it. One check compares the names in a policy with the wiring map, which records the signals and constants that feed each asset. Every state constant except \texttt{S7} is assigned to \texttt{next\_state} somewhere, so \texttt{S7} is the only one with no path to \texttt{current\_state}. In run 1, the first draft of the G5 policy listed all eight state names among its signals, and the symbolic part returned it with the message ``\emph{signal \texttt{S7} has no path to asset \texttt{current\_state} in the wiring map.}'' The second draft repeated the list and received the same message, and the third named only \texttt{current\_state}, \texttt{in} and \texttt{reset} and was accepted.

\subsubsection{LLM-Only Pipeline}
In the LLM-only flow, the model decides how many policies to write. The baseline's task asked it to write a policy and a check for each goal, run the check and report the result. Before writing policies, the baseline makes a notes call in which the model reads the RTL and records its own analysis, and the policy call receives these notes. Runs 1 and 2 wrote a policy for every goal. Run 3 wrote only three, and the saved reasoning of its policy call shows why. It reads ``\emph{From notes: G3 (livelock) present, G4 (dynamic deadlock) present, G5 (unreachable state) present. G1 dead state absent, G2 static deadlock absent. So we need policies for G3, G4, G5.}'' The model had answered two of the five questions while taking notes, and those two goals received no policy. Which goals were covered depended on the run.

\begin{figure}[t]
\centering
\begin{tikzpicture}[cell/.style={minimum width=8.5mm, minimum height=5mm, draw=white, line width=0.8pt, font=\scriptsize\bfseries},
  cv/.style={cell, fill=cSymbolic, text=white}, nc/.style={cell, fill=cData!20, text=cInk}]
  \def\row#1#2#3#4#5#6#7{%
    \node[font=\scriptsize, anchor=east] at (-0.2,#1) {#2};
    \node[#3] at (0.45,#1) {}; \node[#4] at (1.35,#1) {}; \node[#5] at (2.25,#1) {}; \node[#6] at (3.15,#1) {}; \node[#7] at (4.05,#1) {};}
  \foreach \g/\x in {G1/0.45,G2/1.35,G3/2.25,G4/3.15,G5/4.05} \node[font=\scriptsize\bfseries] at (\x,0.45) {\g};
  \node[font=\scriptsize\bfseries, anchor=east] at (-0.2,0.45) {Neurosymbolic};
  \row{0}{run 1}{cv}{cv}{cv}{cv}{cv}
  \row{-0.55}{run 2}{cv}{cv}{cv}{cv}{cv}
  \row{-1.1}{run 3}{cv}{cv}{cv}{cv}{cv}
  \node[font=\scriptsize\bfseries, anchor=east] at (-0.2,-1.75) {LLM only};
  \row{-2.3}{run 1}{cv}{cv}{cv}{cv}{cv}
  \row{-2.85}{run 2}{cv}{cv}{cv}{cv}{cv}
  \row{-3.4}{run 3}{nc}{nc}{cv}{cv}{cv}
  \foreach \y in {0,-0.55,-1.1,-2.3,-2.85} {\foreach \x in {0.45,1.35,2.25,3.15,4.05} \node[font=\scriptsize\bfseries, text=white] at (\x,\y) {\checkmark};}
  \foreach \x in {2.25,3.15,4.05} \node[font=\scriptsize\bfseries, text=white] at (\x,-3.4) {\checkmark};
  \node[font=\scriptsize\bfseries] at (0.45,-3.4) {--}; \node[font=\scriptsize\bfseries] at (1.35,-3.4) {--};
  \node[font=\scriptsize, align=left, anchor=west] at (4.6,-3.4) {answered by\\the model,\\no policy};
  \node[font=\scriptsize, anchor=west] at (-1.9,-4.05) {\checkmark\ = a policy was written for the goal, -- = no policy};
\end{tikzpicture}
\caption{Goals that received a policy in three runs of each pipeline on one design (Case~A). The obligation set gives every goal a policy in every neurosymbolic run. In one baseline run, the model judged two goals absent while taking notes and wrote no policy for them.}
\label{fig:consistency}
\end{figure}

\arxivbreakcaseb
\subsection{Case B: Token Cost}
\label{sec:cases:b}

\subsubsection{Design}
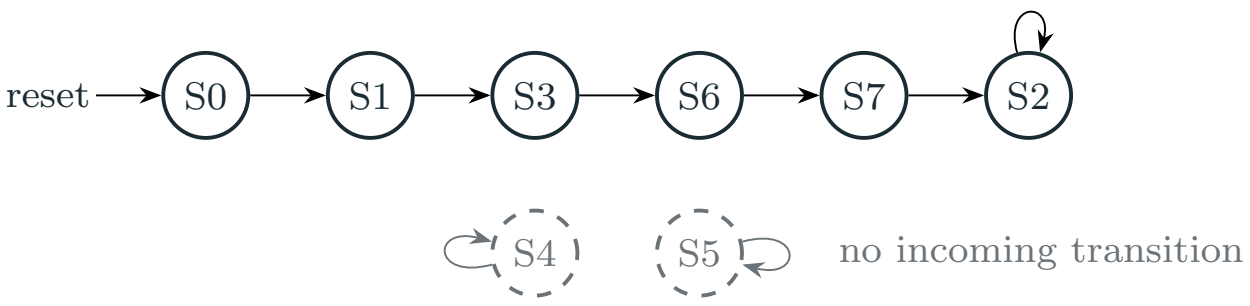
\begin{figure}[t]
\centering
\begin{minipage}[c]{\rtlboxwidth}
\begin{lstlisting}[style=rtl]
always @(posedge clk or posedge reset) begin
  if (reset) begin current_state <= S0; ... end
  else begin
    current_state <= next_state;
    case (current_state)
      S0: next_state <= S1;    S4: next_state <= S4;
      S1: next_state <= S3;    S5: next_state <= S5;
      S2: next_state <= S2;    S6: next_state <= S7;
      S3: next_state <= S6;    S7: next_state <= S2;
    endcase
    ...
\end{lstlisting}
\end{minipage}\figpanelsep
\begin{minipage}[c]{\graphboxwidth}\centering
\begin{adjustbox}{max width=\linewidth}
\begin{tikzpicture}[>={Stealth[length=1.6mm]}, st/.style={circle, draw=cInk, thick, minimum size=6.2mm, inner sep=0pt, font=\scriptsize},
  lb/.style={font=\scriptsize, inner sep=1pt}, every edge/.style={draw, ->, thin}]
  \node[st] (s0) at (0,0) {S0};
  \node[st] (s1) at (1.2,0) {S1};
  \node[st] (s3) at (2.4,0) {S3};
  \node[st] (s6) at (3.6,0) {S6};
  \node[st] (s7) at (4.8,0) {S7};
  \node[st] (s2) at (6.0,0) {S2};
  \node[st, draw=cData, dashed, text=cData] (s4) at (2.4,-1.15) {S4};
  \node[st, draw=cData, dashed, text=cData] (s5) at (3.6,-1.15) {S5};
  \draw[->] (-0.8,0) node[left, lb]{reset} -- (s0);
  \path (s0) edge (s1) (s1) edge (s3) (s3) edge (s6) (s6) edge (s7) (s7) edge (s2);
  \path (s2) edge[loop above, looseness=6] (s2);
  \path[every edge/.append style={draw=cData}] (s4) edge[loop left, looseness=7] (s4) (s5) edge[loop right, looseness=7] (s5);
  \node[lb, text=cData, anchor=west] at ([xshift=6.5mm]s5.east) {no incoming transition};
\end{tikzpicture}
\end{adjustbox}
\end{minipage}
\caption{Case B design: RTL excerpt (\figfirstpos, outputs omitted) and the corresponding state transition graph (\figsecondpos). The design has no data input, so every transition is unconditional.}
\label{fig:caseb}
\end{figure}

An eight-state FSM in 64 lines with a separate \texttt{next\_state} register and no inputs other than clock and reset. Because the design has no data input, the obligations name \texttt{current\_state} itself as the signal that changes the state, and the rule engine still produced the same five obligations as on the other examples. Both pipelines wrote a policy for each of the five goals in all three runs, so the design isolates the cost of reaching the same set of policies. \figurename~\ref{fig:caseb} shows its RTL and the corresponding state transition graph.

\subsubsection{Cost}
Table~\ref{tab:tokens} breaks the tokens down by call, read from the call ledger and the saved usage records. Output tokens include the model's reasoning. Up to the policies, the neurosymbolic pipeline made six calls per run. One call lets the LLM label the roles of the design's signals (Stage~2a), and each of the five obligations gets its own policy call. The baseline made three calls per run. The first chooses which reference sections to read, the second writes the notes, and the third writes all policies. In total, the neurosymbolic pipeline used 15{,}822 to 16{,}671 tokens per run against 21{,}634 to 24{,}335 for the baseline, about 28\% fewer over the three runs. On every one of the seven FSM examples, the neurosymbolic pipeline used fewer tokens on average, between 17\% and 35\% fewer.

\begin{table}[t]
\caption{Tokens per Call up to the Policies, Range over Three Runs (Case B)}
\label{tab:tokens}
\centering
\footnotesize
\begin{tabular}{@{}lrrr@{}}
\toprule
Call & Calls & Input & Output \\
\midrule
\multicolumn{4}{@{}l}{\emph{Neurosymbolic}} \\
\quad Role labeling & 1 & 2{,}961 & 838--1{,}133 \\
\quad Policy, per obligation & 5 & 1{,}717--1{,}856 & 523--832 \\
\quad Total per run & 6 & \multicolumn{2}{r}{15{,}822--16{,}671} \\
\midrule
\multicolumn{4}{@{}l}{\emph{LLM only}} \\
\quad Section selection & 1 & 2{,}718 & 169--260 \\
\quad Notes & 1 & 6{,}081--6{,}300 & 2{,}811--4{,}023 \\
\quad Policies & 1 & 7{,}390--9{,}246 & 2{,}022--2{,}302 \\
\quad Total per run & 3 & \multicolumn{2}{r}{21{,}634--24{,}335} \\
\bottomrule
\end{tabular}
\end{table}

\subsubsection{Sources of the Token Savings}
All of the saving comes before the policy step, where symbolic steps take over work that the baseline gives to the model.
\begin{enumerate}
  \item Before writing policies, the baseline asks the model to choose which reference sections to read and then to write notes on the design. The notes re-derive the states, encodings, idle state and reset behavior from the RTL. These two calls used 11{,}942 to 12{,}991 tokens per run. The neurosymbolic pipeline has no such calls. The parser extracts these facts, and the rule engine decides which weakness rules reach each prompt. Its only call before the policies is the role labeling, which used 3{,}799 to 4{,}094 tokens.
  \item At the policy step, the two pipelines read inputs of similar size. The five neurosymbolic prompts together carry 8{,}877 input tokens, against 7{,}390 to 9{,}246 for the baseline's single prompt. The five calls also wrote more output in total, 3{,}065 to 3{,}700 tokens against 2{,}022 to 2{,}302. At this step, the neurosymbolic pipeline therefore used 11{,}942 to 12{,}577 tokens per run, against 9{,}692 to 11{,}344 for the baseline.
\end{enumerate}
The policy prompts differ in what they carry. Each neurosymbolic prompt holds one obligation, its matched weakness rule with the rule's MITRE quotes, the threat model and the list of real signal names. The baseline's prompt holds the MITRE description of every weakness in the knowledge base, the full RTL and the model's notes. Both pipelines had the same knowledge sources available. As the knowledge base grows, the baseline's prompt grows with it, while each neurosymbolic prompt still carries only the rules that match. We therefore expect the gap to widen with the knowledge base, although we measured it only on the one used here.

\subsection{Case C: Policy Traceability}
\label{sec:cases:c}

\subsubsection{Design}
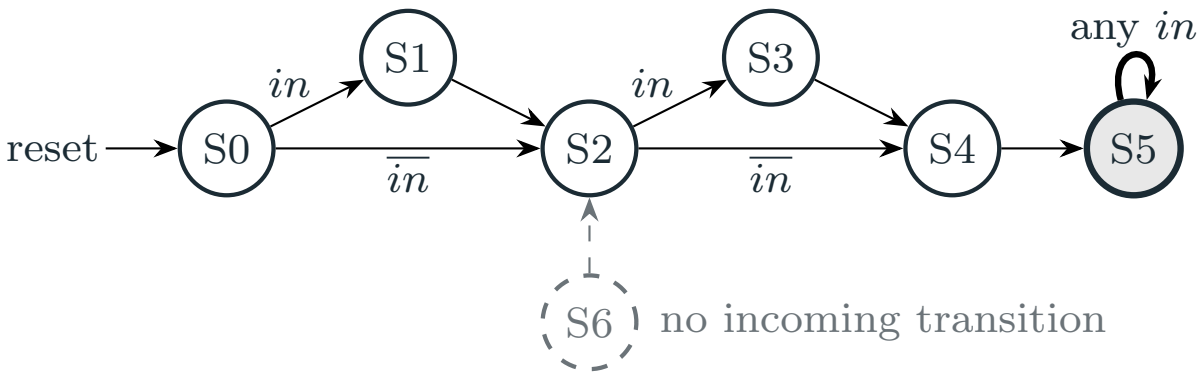
\begin{figure}[t]
\centering
\begin{minipage}[c]{\rtlboxwidth}
\begin{lstlisting}[style=rtl]
always @(posedge clk or negedge reset) begin
  if (reset == 0) begin
    current_state <= S0;  next_state <= S0;
  end else begin
    current_state <= next_state;
    case (current_state)
      ...                  // S0-S3: branch on in
      S4: next_state <= S5;
      S5: next_state <= S5;
      S6: next_state <= S2;
    endcase
  end
end
\end{lstlisting}
\end{minipage}\figpanelsep
\begin{minipage}[c]{\graphboxwidth}\centering
\begin{adjustbox}{max width=\linewidth}
\begin{tikzpicture}[>={Stealth[length=1.6mm]}, st/.style={circle, draw=cInk, thick, minimum size=6.2mm, inner sep=0pt, font=\scriptsize},
  dl/.style={st, fill=gray!18, very thick},
  lb/.style={font=\scriptsize, inner sep=1pt}, every edge/.style={draw, ->, thin}]
  \node[st] (s0) at (0,0) {S0};
  \node[st] (s1) at (1.2,0.6) {S1};
  \node[st] (s2) at (2.4,0) {S2};
  \node[st] (s3) at (3.6,0.6) {S3};
  \node[st] (s4) at (4.8,0) {S4};
  \node[dl] (s5) at (6.0,0) {S5};
  \node[st, draw=cData, dashed, text=cData] (s6) at (2.4,-1.15) {S6};
  \draw[->] (-0.8,0) node[left, lb]{reset} -- (s0);
  \path (s0) edge node[lb, above left]{$in$} (s1) (s0) edge node[lb, below]{$\overline{in}$} (s2) (s1) edge (s2);
  \path (s2) edge node[lb, above left]{$in$} (s3) (s2) edge node[lb, below]{$\overline{in}$} (s4) (s3) edge (s4) (s4) edge (s5);
  \path[every edge/.append style={very thick}] (s5) edge[loop above, looseness=6] node[lb, above]{any $in$} (s5);
  \path[every edge/.append style={draw=cData, dashed}] (s6) edge (s2);
  \node[lb, text=cData, anchor=west] at ([xshift=1mm]s6.east) {no incoming transition};
\end{tikzpicture}
\end{adjustbox}
\end{minipage}
\caption{Case C design: RTL excerpt (\figfirstpos, outputs omitted) and the corresponding state transition graph (\figsecondpos). \texttt{S5} keeps itself as the next state, so the FSM can be held there forever, a static deadlock (G2). \texttt{S6} has no incoming transition.}
\label{fig:casec}
\end{figure}

A seven-state FSM (\texttt{S0} to \texttt{S6}) in 68 lines, whose \texttt{next\_state} is a register updated in the same clocked block as \texttt{current\_state}, so \texttt{current\_state} follows it one cycle later. \texttt{S4} always sets \texttt{next\_state} to \texttt{S5}, and \texttt{S5} sets it to itself, so once both registers hold \texttt{S5} the FSM can stay there forever. The relevant goal is G2, a non-idle state in which the FSM can be held forever (static deadlock). \figurename~\ref{fig:casec} shows the relevant RTL and the corresponding state transition graph.

None of the three designs has a \texttt{default} branch. In Cases A and B every encoding of the 3-bit register is a declared state with its own branch, but in Case C no branch handles the unused encoding \texttt{3'b111}. Reaching it would require corrupting a state register, for example by a fault, which lies outside the prototype's threat model, whose attacker controls only the module inputs.

\subsubsection{Neurosymbolic Pipeline}
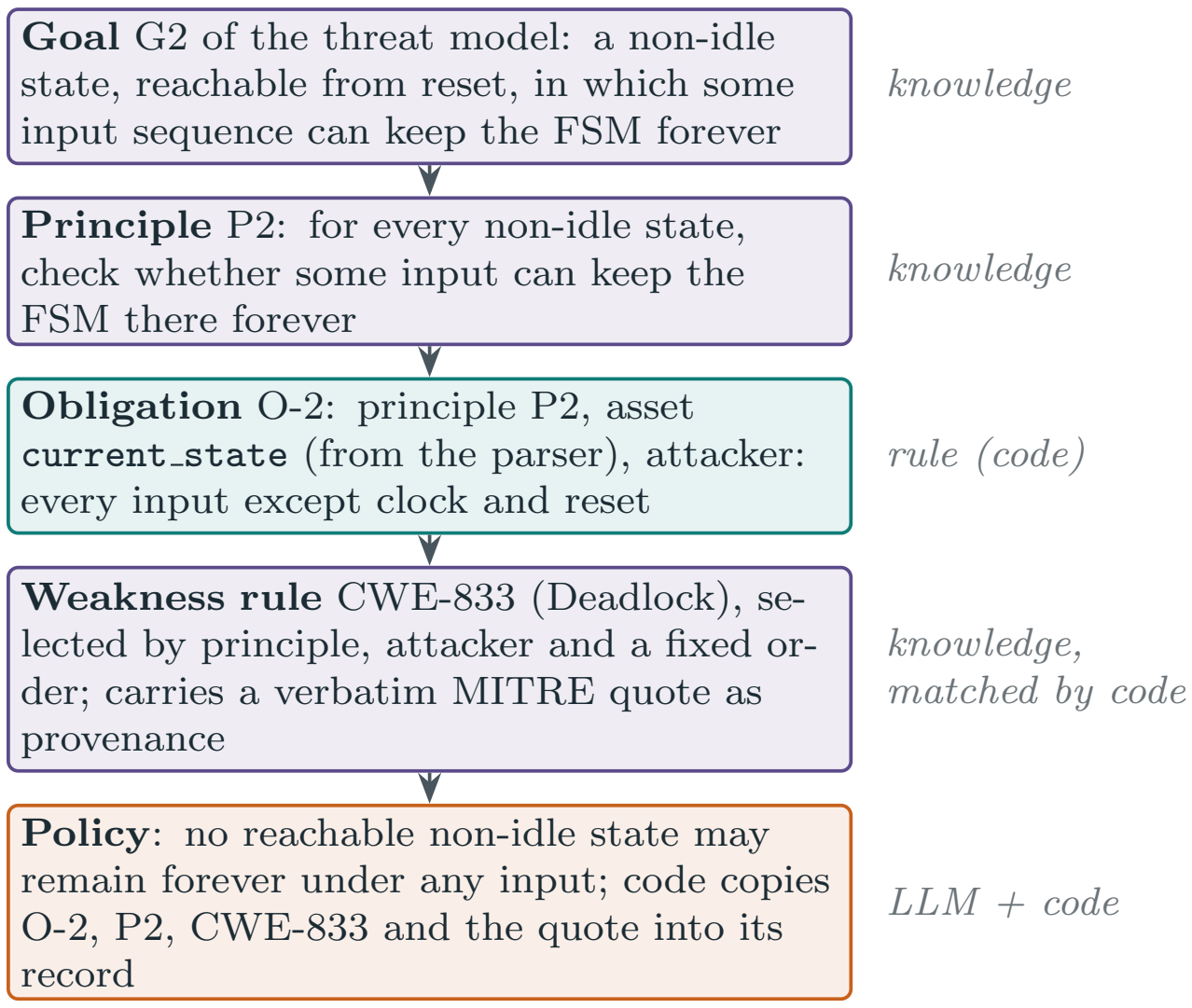
\begin{figure}[t]
\centering
\begin{tikzpicture}[node distance=2.2mm,
  tr/.style={text width=58mm, align=left, inner sep=2.5pt, font=\scriptsize},
  tag/.style={font=\scriptsize\itshape, text=cData, anchor=west}]
  \node[know, tr] (g) {\textbf{Goal} G2 of the threat model: a non-idle state, reachable from reset, in which some input sequence can keep the FSM forever};
  \node[know, tr, below=of g] (p) {\textbf{Principle} P2: for every non-idle state, check whether some input can keep the FSM there forever};
  \node[symbolic, tr, below=of p] (o) {\textbf{Obligation} O-2: principle P2, asset \texttt{current\_state} (from the parser), attacker: every input except clock and reset};
  \node[know, tr, below=of o] (c) {\textbf{Weakness rule} CWE-833 (Deadlock), selected by principle, attacker and a fixed order; carries a verbatim MITRE quote as provenance};
  \node[neural, tr, below=of c] (y) {\textbf{Policy}: no reachable non-idle state may remain forever under any input; code copies O-2, P2, CWE-833 and the quote into its record};
  \foreach \a/\b in {g/p,p/o,o/c,c/y} \draw[flow] (\a) -- (\b);
  \node[tag] at ([xshift=1mm]g.east) {knowledge};
  \node[tag] at ([xshift=1mm]p.east) {knowledge};
  \node[tag] at ([xshift=1mm]o.east) {rule (code)};
  \node[tag, align=left] at ([xshift=1mm]c.east) {knowledge,\\matched by code};
  \node[tag] at ([xshift=1mm]y.east) {LLM + code};
\end{tikzpicture}
\caption{The trace behind one policy (Case~C, goal G2). Every link is a stored field, so a reader can follow the policy back to the threat-model goal. The chain was identical in all three runs.}
\label{fig:trace}
\end{figure}

\figurename~\ref{fig:trace} shows the trace behind the G2 policy. Goal G2 of the threat model maps to principle P2, which asks whether some input sequence can keep the FSM forever in a non-idle state. The rule engine created obligation O-2 for P2 on the parser's state register and attached the best-matching weakness rule among those admitted for P2 and the threat model's attacker, CWE-833 (Deadlock). The rule carries a verbatim quote from MITRE's description of the weakness, stored as its provenance. The LLM wrote the policy text and copied the obligation's identity and weakness rule into the policy, and the symbolic part added the principle and the quote.

Only the wording changed between runs. Run 1 stated that ``\emph{the FSM must not permit any reachable non-idle state to remain forever under any possible input sequence},'' and runs 2 and 3 phrased the same requirement differently. The policy text is written by the LLM because it states a requirement on this design, whereas the MITRE quote describes the weakness in general terms. The quote is therefore stored with the policy as its provenance and is not used as the requirement itself. The obligation, principle, weakness and quote stored with the policy were the same in all three runs. The same held across all 21 neurosymbolic runs on the seven FSM examples, where the rule engine attached CWE-1245 (improper FSMs in hardware logic) to G1 and G5, CWE-833 to G2 and G4, and CWE-606 (unchecked input for loop condition) to G3.

\subsubsection{LLM-Only Pipeline}
The LLM-only pipeline wrote plausible policies for the same design, but the link from goal to weakness was chosen anew in each run and existed only in the model's text (Table~\ref{tab:cwe}). The static-deadlock policy cited CWE-833 in runs 1 and 3 and CWE-835 in run 2. The dead-state policy cited CWE-1245 or CWE-833. One livelock policy cited no weakness, and two runs wrote no livelock policy at all. On the example of Case~A, the baseline's dead-state policy cited no weakness in two of three runs. On a three-state FSM, 11 of the baseline's 15 policies cited none. Across the seven examples, 22 of the baseline's 98 policies cited no weakness.

\begin{table}[t]
\caption{Weakness Cited per Goal in Three LLM-Only Runs of Case C (G4 Cited CWE-1245 in All Runs)}
\label{tab:cwe}
\centering
\footnotesize
\begin{tabular}{@{}llll@{}}
\toprule
Goal & Run 1 & Run 2 & Run 3 \\
\midrule
G1 dead state & CWE-1245 & CWE-833 & CWE-1245 \\
G2 static deadlock & CWE-833 & CWE-835 & CWE-833 \\
G3 livelock & no policy & none cited & no policy \\
G5 unreachable state & CWE-1245 & CWE-1242 & CWE-1245 \\
\bottomrule
\end{tabular}
\end{table}

\subsection{Summary of the Case Studies}
\label{sec:cases:summary}

The three cases point to the same mechanism. Decisions that the baseline leaves to the model on every run (which goals to cover and which weakness a policy belongs to) are made by rules over validated knowledge, and they are recorded. Because the model no longer re-derives the design to make these decisions, the same mechanism also reduces token use (Case~B). The LLM is still essential, because it writes every policy. Its output, however, is accepted only after a symbolic check, and its freedom no longer extends to the parts of the result that a reviewer needs to trust.

\section{Challenges to Adopting the Symbolic Layer and Their Mitigation}
\label{sec:challenges}

A neurosymbolic design moves trust from the model to the symbolic layer, so the weaknesses of symbolic systems become the weaknesses of the whole. The cybersecurity literature on neurosymbolic AI names several of them~\cite{hakim2025neuro,piplai2023knowledge,jalaian2023neurosymbolic}. We discuss the five that matter most for hardware security verification and then present two mitigations.

\arxivpagebreak
\subsection{Inherent Challenges}

\subsubsection{Knowledge Engineering Cost}
Principles, weakness rules, ontology terms, threat models and check recipes must be written, by experts or with the help of an LLM, and every entry must be reviewed by an expert. Expert systems faced the same knowledge acquisition bottleneck. Writing a sufficient number of rules is difficult, and large rule bases accumulate inconsistencies and errors~\cite{kautz2022third}. A recent survey of neurosymbolic security systems still names knowledge engineering as a major barrier to deployment~\cite{hakim2025neuro}, and in hardware security it competes with the same expert time that verification already lacks~\cite{azar2022fuzz,alshaikh2025rethinking}.

\subsubsection{Silent Coverage Gaps}
A rule engine checks only what its rules describe. A weakness with no rule, or a principle that no rule connects to the design, produces no obligation and no warning. Jalaian and Bastian make the same point, noting that symbolic systems work only from predefined knowledge, which limits them against novel threats~\cite{jalaian2023neurosymbolic}. The two kinds of flow therefore fail differently. An LLM-only flow fails by producing an incorrect answer, which a reviewer can inspect, whereas a symbolic flow can fail by never raising the question, which leaves nothing to inspect.

\subsubsection{Fragility of Handwritten Rules and Parsers}
Rules are written against a representation of the design. If the parser misses a construct (a latch inferred from an incomplete \texttt{case} statement, a second FSM driven by the first, a VHDL module in a SystemVerilog flow), or a rule relies on naming conventions, the symbolic layer reasons correctly about the wrong model.

\subsubsection{Modeling Assumptions Inside the Verification Step}
Formal and simulation tools answer the question they are given. Choices such as how a check is started from a given state, which registers are constrained, or how reset is applied are part of the symbolic layer. An abstraction that admits configurations the real design cannot reach can lead a tool to report an incorrect conclusion with no indication that it is incorrect.

\subsubsection{Maintenance and Scale}
Weakness catalogs, standards and designs change. A frozen knowledge base provides reproducibility, but it becomes outdated. Curated knowledge bases cannot keep pace with new zero-day threats~\cite{hakim2025neuro}, and knowledge graphs built from known incidents lack details of emerging ones~\cite{piplai2023knowledge}. Exhaustive methods also do not scale to whole SoCs~\cite{azar2022fuzz,alshaikh2023sharpen}. A framework therefore needs a versioned knowledge base that is re-validated when its sources change, and a way to send large problems to methods that scale.

\subsection{Mitigation 1: LLM Drafting with Gated Admission}

This mitigation addresses the first two challenges. The \emph{knowledge engineering cost} is the main argument usually made against symbolic approaches, and it is where the LLM helps most. In Stage~1 (Section~\ref{sec:framework:stage1}), the LLM performs the costly task of turning natural-language sources into structured rules, while the decision on what enters the base, which requires trust, remains with the gate's automatic checks and human review. Because every admitted rule must carry quotes that match its source verbatim, review reduces to comparing a short structured record with a highlighted source instead of writing the rule from scratch. For \emph{silent coverage gaps}, the rule engine records \emph{near misses} (candidate matches that failed a condition, with the reason), as shown in Table~\ref{tab:nearmiss}, so a reviewer can see where a principle almost applied and decide whether a rule is missing. In the framework, verified outcomes from Stage~3 are returned to the base as evidence, so that trust in an entry rests on verified results rather than on what the model recalls.

\subsection{Mitigation 2: Explicit Uncertainty and Method Routing}

This mitigation addresses the remaining three challenges. \emph{Fragility} and \emph{modeling assumptions} are harder to remove, but they can be made visible and contained. First, so that missing information does not turn into a wrong verdict, each verdict rule should have an explicit \emph{undetermined} outcome, used whenever a required fact is missing or a tool does not reach a decision, instead of falling back to a guess. Second, to keep modeling assumptions in check, start conditions and abstractions should be derived from facts the symbolic layer has itself checked. For example, a check that asks whether a given state can be left should start from that state only if the state has been shown to be reachable from reset. If the check instead forces the FSM into an arbitrary state, the tool may explore behavior that the real design can never exhibit and report a problem that does not exist. Third, against both fragility and modeling assumptions, independent checks of the same policy by two methods turn a single point of failure into a disagreement that a reviewer can see. This also covers a construct that the parser misses silently, which no single check can detect. Finally, for \emph{maintenance and scale}, routing rules (Section~\ref{sec:framework:stage2}) should send a policy to a method that fits it. Exhaustive formal proof suits small state spaces, static analysis suits structural access-control properties, and simulation, emulation or fuzzing suit system-level behavior that formal tools cannot reach~\cite{alshaikh2025repen,saha2026gemfuzz,kande2022thehuzz}. The versioned knowledge base (Section~\ref{sec:framework:kb}) ties every result to the exact knowledge it used, while re-validating the base after a source changes remains an open problem (Section~\ref{sec:future:kb}).

\section{Future Research Directions}
\label{sec:future}

The prototype demonstrates the framework on one class of security goals in small FSMs. Adopting neurosymbolic verification for SoC security requires research in three directions, which respond to the challenges identified in Section~\ref{sec:challenges} and to limitations of current approaches. For each direction, we describe the problem it addresses, the current approaches and their shortcomings, and the contribution that the neurosymbolic combination can make.

\subsection{Scaling Verification to Large-Scale Systems}
\label{sec:future:soc}
Security vulnerabilities in SoCs frequently arise from interactions among IPs, privilege levels and debug interfaces rather than within a single FSM~\cite{alshaikh2025rethinking}. Symbolic techniques for such properties exist. Hardware information flow tracking can detect unintentional design flaws, timing side channels and access control violations~\cite{hu2021ift}, and Unique Program Execution Checking (UPEC) detects covert channels formally without requiring a specification of the expected leakage path~\cite{fadiheh2019upec}. Both techniques, however, are limited in scale. Formal information flow tracking can completely verify IPs and small subsystems but does not scale to complex system-level designs~\cite{hu2021ift}. Unbounded model checking of the UPEC property is usually infeasible for SoCs of realistic size~\cite{fadiheh2019upec}, and some processor bugs can be checked formally only if the entire SoC is loaded into the tool~\cite{kande2022thehuzz}. The outcome of such verification also depends heavily on the quality and completeness of the specified properties, and writing them requires expertise in formal verification, in security and in the design under verification~\cite{hu2021ift}. LLM-based flows have been applied to large SoCs~\cite{tarek2025socurellm}, but a model that is given the code of a whole design is limited by its context window~\cite{zhang2023llm4dv,saha2024llm}.

Research in this direction should decompose an SoC into per-module obligations that are connected by facts about cross-module wiring and privilege, so that each verification problem remains within the reach of a suitable method. The neurosymbolic arrangement contributes three elements. First, the parser and wiring facts of Stage~2a describe how modules connect without placing the design in a prompt. Second, the rule engine of Stage~2b restricts each LLM call to one obligation. Third, the routing rules of Stage~2d send each obligation to a method that scales for it, for example formal checking within a single IP and simulation-based information flow tracking~\cite{hu2021ift} or fuzzing~\cite{kande2022thehuzz,hossain2023socfuzzer} at system level. On the seven FSM examples of Section~\ref{sec:cases}, restricting the model to obligations already reduced average token use by between 17\% and 35\%. At this scale, however, the interpretation facts of Stage~2a, such as which register is privileged and which agent owns a port, can no longer be read from the threat model alone. Naming assets and agents then becomes a central task for the LLM, and checking these names against the design becomes a central task for the symbolic components. Open benchmark platforms with documented vulnerabilities~\cite{alshaikh2025rethinking,tarek2023benchmarking} provide a natural starting point for this work. Widely used LLM benchmarks for hardware, by contrast, consist of relatively small designs and check functional correctness only~\cite{liu2023verilogeval}.

\subsection{Generating Symbolic Artifacts for Formal and Dynamic Verification}
\label{sec:future:artifacts}
Formal and dynamic verification methods depend on artifacts that are still largely written by hand, namely assertions and properties for formal tools and cost functions, rewards and security policies for fuzzers and test generators~\cite{alshaikh2023sharpen,hossain2023socfuzzer,mondol2024rltpg}. Writing these artifacts is costly. Formal verification has a steep learning curve and requires engineering effort that discourages designers from using it~\cite{orenesvera2021autosva}, writing formal specifications is an error-prone and time-consuming manual task~\cite{cosler2023nl2spec}, and defining hardware security properties involves a significant manual undertaking~\cite{deutschbein2021isadora}. Existing automation follows two lines. Symbolic generators derive properties from designer annotations~\cite{orenesvera2021autosva} or mine information flow properties from simulation traces~\cite{deutschbein2021isadora}, but each covers a fixed class of properties, and mining can report false positives when trace coverage is insufficient~\cite{deutschbein2021isadora}. LLM-based generators accept natural-language intent, but their output is often incorrect. Even GPT-4 generated syntactically and semantically incorrect SVA by default~\cite{orenesvera2023llmfv}, LLM-generated SVA that is syntactically correct remains prone to hallucinations~\cite{kang2024fveval}, and only 36.2\% of LLM-generated security assertions compiled in an earlier study~\cite{kande2024security}. Test stimulus generation shows the same pattern, as LLMs achieve satisfactory coverage on straightforward designs but struggle with more complex ones~\cite{zhang2023llm4dv}.

In current LLM-based flows, the correctness of a generated artifact is established either by a formal tool together with an engineer, who must audit every assertion because a proven assertion may prove the wrong property~\cite{orenesvera2023llmfv}, or by human edits to intermediate translations~\cite{cosler2023nl2spec}. The authors of FVEval suggest incorporating tool feedback or external symbolic reasoning tools into LLM-based agents~\cite{kang2024fveval}. Research in this direction should make this check systematic. The LLM would generate artifacts for formal, simulation-based and fuzzing methods, and a validator would confirm before execution that each artifact refers to existing signals and has the form that its check recipe requires, as Stage~3b does for FSM checks. Such a validator would reduce the expert time spent on writing and auditing artifacts and the tool time wasted on malformed ones, and it would bring dynamic methods, whose cost functions are currently written by hand, into the same checked flow. Two questions remain open. The first is how a recipe should be stated for each type of artifact, and the second is how to detect an artifact that is well formed but checks a weaker property than intended.

\subsection{Building and Maintaining the Knowledge Base}
\label{sec:future:kb}
The symbolic layer can check only what its knowledge base describes, and knowledge engineering is the main cost of symbolic approaches (Section~\ref{sec:challenges}). Current alternatives to an explicit, gated knowledge base each leave part of this problem open. Knowledge held in the parameters of an LLM is difficult to interpret or validate~\cite{pan2024unifying}, and providing provenance for the model's decisions and updating its knowledge remain open problems~\cite{lewis2020rag}. Domain-adaptive pre-training distills domain knowledge into model weights at a fraction of the original pre-training cost, but hallucinations must still be mitigated afterwards~\cite{liu2023chipnemo}. Retrieval-augmented generation keeps knowledge in an index that can be inspected and updated without retraining, yet the generator can produce answers that no retrieved document contains, and its authors note that an external knowledge source will probably never be entirely factual~\cite{lewis2020rag}. Knowledge graphs store factual knowledge explicitly, but they are difficult to construct and evolve~\cite{pan2024unifying}. In hardware security, a fine-tuned language model has extracted security properties from SoC documentation, which aided in identifying eight bugs in a Hack@DAC 2022 design~\cite{meng2023unlocking}, and an LLM has generated debugging instructions from CWE examples~\cite{akyash2024selfhwdebug}. These approaches still depend on manually labeled training data~\cite{meng2023unlocking} or on crafted reference examples~\cite{akyash2024selfhwdebug}, and in one reported case an LLM-generated repair was less secure than the flawed original~\cite{akyash2024selfhwdebug}.

Research in this direction should treat knowledge construction as a gated process with three goals. The first goal is to grow the base from new sources, such as CWE releases, standards and specifications, with every admitted entry tied to verbatim source text, so that the knowledge does not depend on what the model recalls. The second goal is to find gaps systematically, using the near misses that the rule engine already records (Table~\ref{tab:nearmiss}) to show where a principle almost applied. The third goal is to keep the base consistent over time, by detecting conflicts between rules drafted from different sources and by re-validating admitted entries when a source, such as a CWE entry, is revised. The neurosymbolic arrangement contributes the gate itself (Section~\ref{sec:framework:stage1}) and the evidence that verified outcomes attach to the knowledge they used. A labeled corpus of vulnerable designs has shown that a symbolic check can admit LLM-generated content at scale. In the Vul-FSM database of 10,000 vulnerable FSM designs, LLM-generated designs were validated with checking tools such as ARC-FSM and JasperGold Superlint and accepted when the tool labels aligned with the LLM's assessment~\cite{saha2024empowering}. Such corpora also provide test material for measuring how complete a knowledge base is.

\section{Conclusion}
\label{sec:conclusion}

LLMs can convert weakness descriptions and specifications written in natural language into policies, properties and tests, an ability that hardware security verification has long lacked. Used alone, however, they hallucinate, lack verifiable knowledge, give verdicts that cannot be audited and vary across runs, and work within a limited, costly context. We outlined a blueprint for a NeSy framework that addresses these weaknesses, in which the LLM proposes and symbolic components decide what knowledge is admitted and what a tool result means. Case studies from a prototype for FSM security goals, compared with an LLM-only baseline, showed that the neurosymbolic pipeline covered every goal in every run, used fewer tokens and let a reviewer follow each policy back to its weakness and threat model. We also discussed how to contain the costs and failure modes of the symbolic layer and identified three directions for future research. We hope this perspective helps move LLM-based hardware security verification from plausible answers toward answers that are checked, explainable through a decision trace, traceable to their sources, consistent across runs and efficient to produce.

\bibliographystyle{IEEEtran}
\bibliography{IEEEabrv,Bibliography}

\end{document}